\documentclass{llncs}
\usepackage[T1]{fontenc}
\usepackage{newtxtext}       % 
\usepackage[varvw]{newtxmath}       % selects Times Roman as basic font

\usepackage{graphicx}
\usepackage{color}
\usepackage[pdfstartview=FitH,pdfpagemode=UseNone,colorlinks=true,citecolor=blue,linkcolor=blue]{hyperref}

\usepackage{mathtools}

\usepackage{csquotes}
\usepackage{tabu}
\usepackage{diagbox}
\usepackage{float}
\usepackage{booktabs}

\usepackage[nameinlink,capitalise]{cleveref}

\DeclarePairedDelimiter\ceil{\lceil}{\rceil}
\DeclarePairedDelimiter\set{\{}{\}}

\newcommand{\cA}{\mathcal{A}}
\newcommand{\cE}{\mathcal{E}}

\newcommand{\Evs}{\cE_s}
\newcommand{\Evz}{\cE_0}
\newcommand{\Nat}{\mathbb{N}}

\newcommand{\send}[1]{{\tt send\,#1}}
\newcommand{\receive}{{\tt receive}}
\newcommand{\sent}[1]{{\tt sent\,#1}}
\newcommand{\received}[1]{{\tt received\,#1}}
\newcommand{\silence}{{\tt silence}}
\newcommand{\msg}[1]{\enquote{\texttt{#1}}}

\newcommand{\IP}{\mathsf{IP}}
\newcommand{\DISJ}{\mathsf{DISJ}}
\newcommand{\EQ}{\mathsf{EQ}}
\newcommand{\D}{\mathrm{D}}
\newcommand{\Dhs}{\mathrm{D}^{\mathrm{hd}}_{\mathrm{s}}}
\newcommand{\Dhz}{\mathrm{D}^{\mathrm{hd}}_{0}}
\newcommand{\Dha}{\mathrm{D}^{\mathrm{hd}}_{\mathrm{a}}}
\newcommand{\Cs}{\Dhs}
\newcommand{\Co}{\Dhz}
\newcommand{\Do}{\Dhz}
\newcommand{\Da}{\Dha}

\DeclareMathOperator{\operatorClassP}{{\sf P}}
\newcommand{\classP}{\ensuremath{\operatorClassP}}
\newcommand{\zo}{\{0,1\}}
\newcommand{\zon}{\zo^n}

\let\ge=\geqslant
\let\le=\leqslant

\begin{document}

\title{Improved Bounds on Half-Duplex Communication~Complexity}

\author{Yuriy~Dementiev\inst{1,2}\orcidID{0000-0003-3881-3552} 
    \and Artur~Ignatiev\inst{1,2}\thanks{Corresponding author.}\orcidID{0000-0002-1960-5064}
    \and Anna~Kogan\inst{4}
    \and Ivan~Mihajlin\inst{5}\orcidID{0009-0000-1019-5719}
    \and Timofey~Moskalenko\orcidID{0009-0005-2517-9478}\inst{1}
    \and Varvara~Prozorova\inst{1}
    \and Anastasiia~Salimova\inst{6}
    \and Lev~Shpraidun\inst{7}
    \and Alexander~V.~Smal\inst{5}\orcidID{0000-0002-8241-5503}
    \and Tatiana~Valinurova\inst{3}
}

\authorrunning{Y.~Dementiev et al.}

\institute{Saint Petersburg State University, Saint Petersburg, Russia
    \and St. Petersburg Department of Steklov Mathematical Institute of Russian Academy of Sciences, Saint Petersburg, Russia
    \email{artur.ignatev@csspace.io}
    \and Steklov Mathematical Institute of the Russian Academy of Sciences, Moscow, Russia
    \and Moscow Center for Advanced Studies, Moscow, Russia
    \and JetBrains Research, Paphos, Cyprus
    \and HSE University, Moscow, Russia
    \and ITMO University, Saint Petersburg, Russia
}

\maketitle

\begin{abstract}
We continue the study of half-duplex communication complexity, a~model introduced in~\cite{HIMS18} and further studied in~\cite{DISSU21}, in which each player can either send a~bit or listen in each round, similarly to communication over a~walkie-talkie.
We give a~proof of the $\lceil n/2\rceil+2$ upper bound for the Inner Product function in the model with silence, previously announced without proof in the updated version of~\cite{HIMS18full}. We also prove new upper bounds for Inner Product and Disjointness in the model with zero.
Finally, we determine the half-duplex communication complexity of a~uniformly random Boolean function up to an additive constant: with high probability, it is $n/\log_2 3 + O(1)$ in the model with silence and $n + O(1)$ in the models with zero and with an adversary.

\end{abstract}

\section{Introduction}

Communication complexity is a~powerful tool with applications across many areas of computer science, including algorithms, circuit complexity, and proof complexity.
In the classical model of communication complexity introduced by Yao~\cite{Yao79}, two players, Alice and Bob, aim to compute $f(x,y)$ for some function $f$, where Alice knows only $x$, and Bob knows only $y$. The players can communicate by exchanging bits, one bit per round, until both parties determine the value of $f(x,y)$. There are many generalizations of this model, such as randomized, nondeterministic, and multiparty communication complexity. Throughout this paper, all communication protocols are deterministic.

The essential property of the classical model is that in each round of communication, one player sends a~bit, and the other receives it.
In~\cite{HIMS18}, the authors proposed a~model in which the players communicate over a~\emph{half-duplex channel}. A~well-known example of half-duplex communication is talking over a~walkie-talkie: one person holds the ``push-to-talk'' button to speak, while the other keeps it released to listen. If both parties speak simultaneously, they do not hear each other. 

Formally speaking, in every round, each player chooses one of three actions: 
\msg{send~0}, \msg{send~1}, or \msg{receive}. This induces three types of rounds: a~\emph{classical round}, when one player sends a~bit while the other receives; a~\emph{wasted round}, when both players send, and both messages are lost; and a~\emph{silent round}, when both players receive.
Hoover et al.~\cite{HIMS18} considered three variations of this model based on what happens in silent rounds: the half-duplex models \emph{with silence}, \emph{with zero}, and \emph{with an adversary}.

The motivation for half-duplex communication models stems from the study of Karchmer--Wigderson games~\cite{KW88} for the multiplexer relation~\cite{EIRS01}.
Half-duplex communication has subsequently been used in several works on variants of the KRW conjecture~\cite{MS20,IMS22,Wu23,Meir25}.
In these applications, half-duplex protocols naturally arise when two players follow potentially different communication protocols and their choices of who sends and who receives are not synchronized.

At the same time, half-duplex communication is a~natural communication model in its own right.
Its complexity can differ substantially from classical deterministic communication complexity, and even basic functions whose classical deterministic complexity is completely understood exhibit nontrivial behavior in the half-duplex setting.
Our goal in this paper is therefore to better understand the power of half-duplex communication itself and to quantify the savings it can provide for canonical communication problems.

Every classical deterministic protocol is a~valid half-duplex protocol. Conversely, a~half-duplex protocol of depth $d$ in the models with zero or with an adversary can be simulated classically in at most $2d$ rounds, whereas a~protocol of depth $d$ in the model with silence can be simulated in at most $3d$ rounds~\cite{HIMS18full}.
Thus, constant factors matter when one compares these models with classical deterministic communication.

The half-duplex communication complexity of functions $\zon\times\zon\to\zo$ was studied in the original work~\cite{HIMS18} and further investigated in~\cite{DISSU21}. 
It was shown that half-duplex communication complexity not only differs quantitatively from classical complexity, but also exhibits qualitatively different behavior. 
For example, in classical communication complexity, the Equality, Disjointness, and Inner Product functions all have complexity $n+1$.
This coincidence is specific to deterministic communication: Equality admits constant-cost public-coin randomized protocols, whereas Disjointness and Inner Product have linear bounded-error randomized communication complexity; moreover, Disjointness has logarithmic co-nondeterministic complexity.
In the half-duplex setting, the known deterministic bounds for these functions exhibit substantially different behavior. In particular, Equality admits protocols of complexity $n/\log_2 5+o(n)$ in the model with silence and $n/\log_2 3+o(n)$ in the model with zero, while the best known bounds for Inner Product and Disjointness are different; see \Cref{tab:overview-results}.

Although our upper-bound results concern only the models with silence and with zero, the model with an adversary will reappear in \Cref{sec:oracle}, where we transfer a~lower bound from communication with a~single-bit equality oracle.

\subsection{Overview of Results}\label{sec:results}
We continue the line of research initiated in~\cite{HIMS18,DISSU21}.
Our main results are as follows:

\begin{enumerate}
    \item \textbf{Inner Product, model with silence.}\ For every $n\in\Nat$,
$
    \Cs(\IP_n)\le \left\lceil\frac n2\right\rceil+2.
$

\item\textbf{Inner Product, model with zero.}\ For every $n\in\Nat$,
$
\Co(\IP_n)\le \left\lceil\frac{7n}{8}\right\rceil+4.
$

\item\textbf{Disjointness, model with zero.}\ 
$\Co(\DISJ_n)\le 0.6615n+O(\log^2 n).$

\item\textbf{Random functions.}\ 
Let $f:\{0,1\}^n\times\{0,1\}^n\to\{0,1\}$ be chosen uniformly at random.
Then, with probability $1-o(1)$,
$
    \lfloor{n/ \log_2 3}\rfloor
    \le \Cs(f)
    \le
    \lceil n /\log_2 3\rceil+1,
$
and $n-1\le \Co(f)\le \Da(f)\le n+1.$
\end{enumerate}

The upper bound for Inner Product in the model with silence (see~\Cref{thm:ub-ip-in-s}) matches the lower bound of~\cite{HIMS18full} up to an additive constant. The bound was announced, without proof, in an updated version of~\cite{HIMS18full}; we include a~proof here. The protocol underlying this bound also exposed a~flaw in the stronger lower bound claimed in the conference version of~\cite{HIMS18} (see~\Cref{rm:ip}).
For several years, it was unknown whether $\IP_n$ could be computed in fewer than $n$ rounds in the model with zero. We answer this question affirmatively by proving the upper bound
$\Co(\IP_n)\le\ceil{7n/8}+4$ (see~\Cref{th:ip0}).
Moreover, \Cref{Cor:random-lb} shows that a~uniformly random function has complexity at least $n-1$ with high probability, so $\IP_n$ is not among the hardest functions in this model. We show a~similar lower bound for the model with silence: in this model, neither Inner Product nor Disjointness is among the hardest functions (see~\Cref{thm:random-silence}).
The main challenge is to exploit half-duplex communication without requiring the players to fully determine the contribution of each block.
For $\IP_n$ with silence, we overcome this by maintaining local parity accumulators whose XOR gives the correct result.
For $\IP_n$ with zero, the key idea is to simplify the function using locally computable corrections, allowing us to use a more efficient protocol.
For $\DISJ_n$ with zero, we improve the recursive approach by considering asymmetric cases, some of which can be reduced to the easier Equality problem.
These ideas suggest that local transformations of functions and reductions to simpler problems can be useful in designing half-duplex protocols.
For a~comparison with previously known results, see~\Cref{tab:overview-results}.

Hoover et al.~\cite{HIMS18,HIMS18full} introduced the three half-duplex models, established their basic relations with classical deterministic communication, proved lower bounds for Equality and Inner Product, and gave upper bounds for Equality and Disjointness. Dementiev et al.~\cite{DISSU21} proved lower bounds for Disjointness in all three models and established the upper bound
$
    \Dhz(\DISJ_n)\le 3n/4+o(n).
$
Before the present work, the best known upper bound for $\Dhz(\IP_n)$ was the trivial bound $n+1$. We obtain the first nontrivial upper bound for $\Dhz(\IP_n)$, improve the zero-model upper bound for Disjointness, and determine the complexity of random functions up to an additive constant.

\begin{table}[ht]
\centering
\small
\renewcommand{\arraystretch}{1.15}
\setlength{\tabcolsep}{8pt}
\caption{
Comparison of previously known bounds and the bounds from this paper.
}
\begin{tabular}{@{}llcc@{}}
\toprule
Model with & Bound type & $\IP_n$ & $\DISJ_n$ \\
\midrule
silence
  & known upper bound
  & $\lceil n/\log_2 3\rceil+1$~\cite{HIMS18full}
  & $\lceil n/2\rceil+2$~\cite{HIMS18full} \\
  & new upper bound
  & $\lceil n/2\rceil + 2$
  & --- \\
  & known lower bound
  & $n/2$~\cite{HIMS18full}
  & $n\log_{5}2 > 0.43067n$~\cite{DISSU21} \\
\midrule
zero
  & known upper bound
  & $n+1$
  & $3n/4+O(\log^2 n)$~\cite{DISSU21} \\
  & new upper bound
  & $\lceil 7n/8\rceil + 4$
  & $0.6615 n + O(\log^2 n)$ \\
  & known lower bound
  & $n\log_{\frac{2}{3-\sqrt{5}}}2 > 0.72021n$~\cite{HIMS18full}
  & $n\log_{3}2 > 0.63092n$~\cite{DISSU21} \\
\bottomrule
\end{tabular}
\label{tab:overview-results}
\end{table}

\section{Half-Duplex Communication Complexity}\label{sec:de}

In this section, we give a~formal definition of two half-duplex communication complexity models:  \emph{with silence} and \emph{with zero}. 

Consider the following game with two players. Alice and Bob aim to compute a~function $f\colon X\times Y\to Z$ on an input $(x,y)\in X\times Y$. Throughout this paper, we use $X=Y=\zon$ and $Z=\zo$. The function $f$ is known to both players, but the input is distributed between them: Alice receives $x$, whereas Bob receives $y$. They communicate in order to determine $f(x,y)$. Alice and Bob can exchange bits using a~half-duplex communication channel together with a~synchronizing mechanism (e.g., a~synchronized clock), which allows them to organize communication in rounds.
In every round, each player chooses one of three \emph{actions}: \msg{send 0}, \msg{send 1}, or \msg{receive}. 
Note that in the classical communication complexity model, whenever one player sends a~bit, the other always receives it; the information is never lost, and each player always knows the other's action. In the half-duplex communication model, three situations may arise:
\begin{itemize}
    \item \emph{classical round:} one player chooses to send some bit $b$ while the other player chooses to receive. In this case, the receiving player receives the bit $b$.

    \item \emph{wasted round:} both players choose to send some bits. In this case, the messages are lost, and the players do not learn any information (i.e., neither player learns anything about the other player's action).

    \item \emph{silent round:} both players choose to receive. 
    
    In \cite{HIMS18}, the authors suggested three ways to define what happens in silent rounds:
    \begin{enumerate}
        \item \emph{half-duplex model with silence:} the players receive a~special symbol $\silence$ meaning that no message was sent over the channel.

        \item \emph{half-duplex model with zero:} both players receive $0$. 
        
        (Note that a~player who received $0$ cannot distinguish a~silent round from a~classical round in which the other player sent $0$.)

        \item \emph{half-duplex model with an adversary:} the players receive arbitrary bits, not necessarily the same.
    \end{enumerate}
\end{itemize}

The formal definitions and the upper-bound results in this paper concern the first two models. The model with an adversary is used only in \Cref{sec:oracle} for transferring a~lower bound. For its formal definition, we refer to~\cite{HIMS18full,DV23}.

To be able to compute $f$ for all possible inputs $(x,y)\in X\times Y$, Alice and Bob have to follow a~\emph{communication protocol} that defines their actions on all inputs.

\begin{definition}\label{def:hds-protocol}
    A~\emph{half-duplex communication protocol with silence} for a~function $f\colon X\times Y\to Z$
    is a~pair of rooted trees $(T_A,T_B)$ of arity at most five such that:
    \begin{itemize}
        \item every leaf $l$ is labeled with some $z_l\in Z$,
        \item every internal node $v\in T_A$ is labeled with a~pair of functions $g_v:X\to\cA$ and $h_v:\Evs\to D(v)$,
              where $D(v)$ denotes the set of children of $v$, 
              \[
              \cA=\{\send{0},\send{1},\receive\}
              \]
              is the set of \emph{actions}, 
              \[
              \Evs=\{\sent{0},\sent{1},\received{0},\received{1},\silence\}
              \] is the set of \emph{events};
        \item similarly, every internal node $u\in T_B$ is labeled with a~pair of functions $g_u:Y\to\cA$ and $h_u:\Evs\to D(u)$.
    \end{itemize}
    For any $(x,y) \in X\times Y$, a~half-duplex communication protocol with silence defines \emph{Alice's and Bob's traces}
    $\pi_A(x,y)$ and $\pi_B(x,y)$ as the 
    sequences of nodes $v_1,\dots,v_t\in T_A$ and $u_1,\dots,u_t\in T_B$
    such that:
    \begin{itemize}
        \item $v_1$ and $u_1$ are the roots of $T_A$ and $T_B$,
        \item $v_t$ and $u_t$ are leaves,
        \item for every $i\in\{1,\dots,t-1\}$, it holds that
          \[
              v_{i+1}=h_{v_i}\!\bigl(\phi\bigl(g_{v_i}(x),g_{u_i}(y)\bigr)\bigr),\qquad
              u_{i+1}=h_{u_i}\!\bigl(\phi\bigl(g_{u_i}(y),g_{v_i}(x)\bigr)\bigr),
          \]
          where $\phi:\cA\times\cA\to\Evs$ and the value of $\phi(a_1, a_2)$ is defined by the following table:
          \begin{center}
          \begin{tabu}{c|[1pt]c|c|c}
            \diagbox[height=20pt,width=20mm]{$a_1$}{$a_2$}
            & $\send{0}$ & $\send{1}$ & $\receive$ \\\tabucline[1pt]{-}
            $\send{0}$  & $\sent{0}$ & $\sent{0}$ & $\sent{0}$ \\\hline
            $\send{1}$  & $\sent{1}$ & $\sent{1}$ & $\sent{1}$ \\\hline
            $\receive$  & $\received{0}$ & $\received{1}$ & $\silence$
          \end{tabu}
          \end{center}
          (i.e., the function $\phi$ maps a~player's own action $a_1$ and the other player's action $a_2$ to the resulting event).
    \end{itemize}

    A~protocol \emph{computes} a~function $f$ if for any $(x,y)\in X\times Y$, both players' traces end in leaves with the same label $z = f(x,y)$. The depth of a~protocol is the maximum, over all inputs $(x,y)$, of the number of rounds in the corresponding execution. The \emph{half-duplex communication complexity with silence}, denoted by $\Cs(f)$, is the minimum depth of a~protocol computing $f$.
\end{definition}

\begin{definition}
    A~\emph{half-duplex communication protocol with zero} 
    for a~function $f\colon X\times Y\to Z$ is defined analogously to \Cref{def:hds-protocol}, with trees of arity at most four and event set
$
    \Evz=\{\sent{0},\sent{1},\received{0},\received{1}\}
$
(without \texttt{silence}), where $\phi(\receive,\receive) := \received{0}$.
\end{definition}

In the model with silence, a listening player can
distinguish three symbols: $0$, $1$, and $\silence$.
Thus, Alice can send an $n$-bit string in
$\lceil n/\log_2 3\rceil$ rounds.
The advantage of the model with zero is less obvious,
but \Cref{th:ip0} gives $\Do(\IP_n)\le\lceil 7n/8\rceil+4$,
whereas $\D(\IP_n)=n+1$.
Hence, the zero model computes $\IP_n$ more efficiently
than the classical model for sufficiently large $n$.

\section{Upper Bounds}\label{sec:UB}
In this section, we prove three upper bounds on half-duplex communication complexity: two for Inner Product and one for Disjointness.

\subsection{Inner Product}
\emph{The Inner Product function} $\IP_n:\zon\times\zon\to\zo$ is defined by 
\[
\IP_n(x,y) = \bigoplus_{i=1}^n x_i\cdot y_i = \sum_{i=1}^n x_i\cdot y_i \pmod{2}.
\]
This is one of the hardest functions in deterministic classical communication complexity: its deterministic communication complexity is exactly $n+1$. In other words, the trivial protocol, in which Alice sends all her bits to Bob and Bob computes the result and sends it back to Alice, is optimal. For the half-duplex model with silence, one might expect this function to have complexity roughly $n/\log_2 3$ (as Alice can send her entire input to Bob using this number of rounds).
The following theorem shows that the players can compute Inner Product more efficiently.

\begin{theorem}\label{thm:ub-ip-in-s} For any $n\in\Nat$,
    $
        \Cs(\IP_n)\le \ceil*{\frac{n}{2}}+2.
    $
\end{theorem}
\begin{remark}\label{rm:ip}
    The conference version of the paper introducing half-duplex communication complexity~\cite[Theorem~18]{HIMS18} claimed the lower bound $\Cs(\IP_n)\ge n/1.67$.
    The updated full version~\cite{HIMS18full} explains that the proof contains a~critical flaw and removes this lower bound. It also announces the upper bound $\Cs(\IP_n)\le n/2+2$, attributed there to Tatiana Valinurova (Gladysh), but does not include its proof. We provide a~proof here.
\end{remark}

\begin{proof}[of \Cref{thm:ub-ip-in-s}] For simplicity, we assume that $n$ is even. In the case of odd $n$, Alice and Bob can append one zero coordinate to each input without changing the value of the function. 
During the communication, the players will maintain two \emph{accumulators}: Alice will maintain a~bit $a\in\zo$, and Bob will maintain a~bit $b\in\zo$. Initially $a=b=0$. 

For $i\in\{1,\dotsc,n/2\}$, we will refer to the pairs of input bits  
$x_{2i-1},x_{2i}$ and $y_{2i-1},y_{2i}$ as \emph{Alice's $i$th block} and \emph{Bob's $i$th block}, respectively. In round $i$, the players choose their actions based on the bits in their $i$th blocks, and their goal is to account for the contribution
\[
\delta_i=x_{2i-1}y_{2i-1} \oplus x_{2i}y_{2i}.
\]
Consider the following rules for Alice's and Bob's actions. In round $i$, Alice chooses her action depending on the bits $x_{2i-1},x_{2i}$. For simplicity, we will write the bits of a~block without a~comma:
\[
00\mapsto \send{0}, \qquad
01\mapsto \send{1}, \qquad
10\mapsto \receive, \qquad
11\mapsto \receive.
\]
Similarly, in round $i$, Bob chooses his action depending on the bits $y_{2i-1},y_{2i}$:
\[
00\mapsto \send{0}, \qquad
01\mapsto \receive, \qquad
10\mapsto \send{1}, \qquad
11\mapsto \receive.
\]
A player flips their accumulator in round $i$ if either
\begin{itemize}
    \item the current block is $01$ or $10$ and the event is $\received{1}$, or 
    \item the current block is $11$ and the event is not $\received{0}$.
\end{itemize}
A player with block $00$ never flips their accumulator.

Let $a_i,b_i\in\zo$ indicate whether Alice's and Bob's accumulators, respectively, are flipped in round $i$.
We now show that
$
a_i\oplus b_i=\delta_i.
$
Indeed, we distinguish the following cases:

\begin{enumerate}
    \item If at least one of the blocks is $00$, then neither accumulator is flipped, so $(a_i,b_i)=(0,0)$, and $\delta_i=0$.

    \item If the blocks are $(01,10)$ or $(10,01)$, then neither player receives $1$; hence again $(a_i,b_i)=(0,0)$ and $\delta_i=0$.

    \item If the blocks are $(01,01)$, then Bob receives $1$ and flips his accumulator, while Alice does not. Thus $(a_i,b_i)=(0,1)$ and $\delta_i=1$.

    \item If the blocks are $(10,10)$, then Alice receives $1$ and flips her accumulator, while Bob does not. Thus $(a_i,b_i)=(1,0)$ and $\delta_i=1$.

    \item If exactly one of the blocks is $11$ and the other one is $01$ or $10$, then only the player with block $11$ flips their accumulator. Hence $(a_i,b_i)$ is either $(1,0)$ or $(0,1)$, and in both cases $\delta_i=1$.

    \item If the blocks are $(11,11)$, then both players flip their accumulators, so $(a_i,b_i)=(1,1)$, while $\delta_i = 1\cdot 1 \oplus 1\cdot 1 = 0$.
    
\end{enumerate}
Therefore, after processing the first $k$ blocks, 
$
a\oplus b=\bigoplus_{i=1}^k \delta_i.
$
In the last two rounds, Alice sends the value of $a$ to Bob, who computes $\IP_n(x,y) = a\oplus b$ and sends it to Alice.\qed
\end{proof}

The following theorem establishes an upper bound on the half-duplex communication complexity of Inner Product in the model with zero.
\begin{theorem}\label{th:ip0} For any $n\in\Nat$,
    $
        \Co(\IP_n) \le \ceil*{\frac{7n}{8}} + 4.
    $
\end{theorem}
\begin{proof}
Similarly to the proof of~\Cref{thm:ub-ip-in-s}, Alice and Bob will view their inputs $x,y\in\zon$ as sequences of $\lceil n/2\rceil$ blocks of length 2. If $n$ is odd, both players append a~zero to their inputs.
Consider the matrix defining the values of the function $\IP_2(u,v)$:
\begin{center}
    \begin{tabu}{c|[1pt]c|c|c|c}
        \diagbox{$u$}{$v$} & 00 & 01 & 10 & 11 \\\tabucline[1pt]{-}
        00           & 0           & 0           & 0           & 0           \\\hline
        01           & 0           & 1           & 0           & 1           \\\hline
        10           & 0           & 0           & 1           & 1           \\\hline
        11           & 0           & 1           & 1           & 0
    \end{tabu}
\end{center}
The crucial idea of the protocol is to decompose $\IP_2$ into the XOR of three functions.
The goal is to reduce the number of entries equal to $1$ in the function matrix. We flip all entries in the row indexed by $11$ and then all entries in the column indexed by $11$. This leads to the following decomposition:
\[
    \IP_2(u,v) = \psi(u,v) \oplus [u = 11] \oplus [v = 11].
\]
The resulting function $\psi(u,v)$ is given by the following table:
\begin{center}
    \begin{tabu}{c|[1pt]c|c|c|c}
        \diagbox{$u$}{$v$} & 00 & 01 & 10 & 11 \\\tabucline[1pt]{-}
        00           & 0           & 0           & 0           & \textbf{1}           \\\hline
        01           & 0           & 1           & 0           & \textbf{0}           \\\hline
        10           & 0           & 0           & 1           & \textbf{0}           \\\hline
        11           & \textbf{1}           & \textbf{0}           & \textbf{0}           & \textbf{0}
    \end{tabu}
\end{center}
Note that this decomposition decreases the number of entries equal to $1$ from six to four.

Let $u_i$ and $v_i$ denote Alice's and Bob's $i$th blocks, respectively. Then
\[
    \begin{aligned}
    \IP_n(x,y)  &= \bigoplus_{i=1}^{\ceil{n/2}} \IP_2(u_i,v_i) = 
                 \bigoplus_{i=1}^{\ceil{n/2}} \bigl(\psi(u_i,v_i) \oplus [u_i = 11] \oplus [v_i = 11] \bigr) \\
                &= \left(\bigoplus_{i=1}^{\ceil{n/2}} \psi(u_i,v_i) \right) 
                \oplus \left(\bigoplus_{i=1}^{\ceil{n/2}} [u_i = 11] \right) 
                \oplus \left(\bigoplus_{i=1}^{\ceil{n/2}} [v_i = 11] \right) \\
                &= \left(\bigoplus_{i=1}^{\ceil{n/2}} \psi(u_i,v_i) \right)
                \oplus \left(\#_x(11) \bmod 2 \right) 
                \oplus \left(\#_y(11) \bmod 2 \right),
    \end{aligned}
\]
where $\#_x(11)$ and $\#_y(11)$ denote the numbers of blocks $11$ in $x$ and $y$, respectively.
Thus, we have reduced computing $\IP_n$ to computing the parity of $\psi$ across all blocks and two local correction terms, $\#_x(11)\bmod 2$ and $\#_y(11)\bmod 2$, which Alice and Bob can compute from their respective inputs without communication. We are now ready to describe the protocol.

For blocks $a,b\in\{00,01,10,11\}$, let $\#(a,b):=\bigl|\{i:(u_i,v_i)=(a,b)\}\bigr|$.

\paragraph*{Preprocessing stage.}
Alice chooses the most frequent block $u$ in $x$, breaking ties according to a~fixed order known to both players, and sends $u$ to Bob in two rounds. Based on the value of $u$, the players choose their strategies for the two main stages of the protocol. In each of Stages~1 and~2, each player uses the trigger block specified in \Cref{tab:other-cases}.
\begin{table}[ht]
    \centering
    \caption{Strategies of Alice and Bob based on the most frequent block in $x$.}
    \label{tab:other-cases}
    \begin{tabu}{l|[1pt]c|c|c|c}
        Most frequent block in $x$ & 00 & 01 & 10 & 11 \\\tabucline[1pt]{-}
        Alice's block in Stage~1 & 00 & 01 & 10 & 11 \\\hline
        Bob's block in Stage~1   & 00 & 10 & 01 & 11 \\\tabucline[1pt]{-}
        Alice's block in Stage~2 & 01 & 00 & 11 & 10 \\\hline
        Bob's block in Stage~2   & 10 & 00 & 11 & 01 
    \end{tabu}
\end{table}

The quantities learned by the players in the two stages are as follows:
\begin{center}
    \begin{tabu}{c|[1pt]c|c|c|c}
        $u$
        & Alice, Stage~1
        & Bob, Stage~1
        & Alice, Stage~2
        & Bob, Stage~2
        \\\tabucline[1pt]{-}
        00 & $\#(11,00)$ & $\#(00,11)$ & $\#(10,10)$ & $\#(01,01)$ \\\hline
        01 & $\#(10,10)$ & $\#(01,01)$ & $\#(11,00)$ & $\#(00,11)$ \\\hline
        10 & $\#(01,01)$ & $\#(10,10)$ & $\#(00,11)$ & $\#(11,00)$ \\\hline
        11 & $\#(00,11)$ & $\#(11,00)$ & $\#(01,01)$ & $\#(10,10)$
    \end{tabu}
\end{center}

\paragraph*{Stage~1.}
Alice and Bob iterate over all block positions, one position per round.
Alice sends $1$ if and only if her block is her Stage~1 trigger block from \Cref{tab:other-cases}; otherwise, she receives.
Bob acts analogously.

Let us spell out why the quantities in the table are learned.
Suppose first that $u=00$.
Then Alice sends exactly on positions with $u_i=00$, while Bob sends exactly on positions with $v_i=00$.
Hence Alice, who receives on every position with $u_i=11$, receives $1$ exactly on the positions with $(u_i,v_i)=(11,00)$.
She therefore learns $\#(11,00)$.
Similarly, Bob receives on every position with $v_i=11$ and receives $1$ exactly on the positions with $(u_i,v_i)=(00,11)$, so he learns $\#(00,11)$.

The same reasoning applies to every column of \Cref{tab:other-cases}. In each case, Alice's Stage~1 quantity has the form $\#(a,b)$, where $b$ is Bob's trigger block and $a$ is a~block on which Alice receives. Alice can therefore count this quantity by restricting to positions with her block equal to $a$ and counting those in which she receives $1$. Symmetrically, Bob obtains his Stage~1 quantity by restricting to the appropriate value of his own block and counting received $1$'s. Hence the two Stage~1 quantities are exactly those displayed in the table.

A round is silent if both players receive. Since no player ever sends $0$, a~player observes $\received{0}$ if and only if the round is silent, so both players can identify all silent positions. Since Alice's trigger block is the most frequent block $u$, the number of silent rounds is at most
$
    \frac{3}{4}\ceil*{\frac{n}{2}}
    \le \frac{3(n+1)}{8}.
$

\paragraph*{Stage~2.}
Alice and Bob iterate only over the positions that were silent in Stage~1. In each such position, Alice sends $1$ if and only if her block is her Stage~2 trigger block from \Cref{tab:other-cases}; otherwise, she receives. Bob acts analogously.

Again, consider first the case $u=00$.
The Stage~2 trigger blocks are $01$ for Alice and $10$ for Bob.
Among the positions retained from Stage~1, Alice therefore receives $1$ exactly at positions with block pair $(10,10)$, and Bob receives $1$ exactly at positions with block pair $(01,01)$.
Thus Alice learns $\#(10,10)$ and Bob learns $\#(01,01)$.

For the other three values of $u$, the same argument with the trigger blocks from \Cref{tab:other-cases} gives exactly the two Stage~2 quantities shown in the table.
All pairs counted in Stage~2 are among the positions that were silent in Stage~1.

Thus, for every value of $u$, the two stages together count exactly the four pairs
\[
    (00,11),\quad (01,01),\quad (10,10),\quad (11,00),
\]
which are precisely the entries on which $\psi$ is equal to $1$. Stage~2 uses at most $3(n+1)/8$ rounds.

\paragraph*{Final stage.}
Let $p_A$ be the parity of the sum of the two quantities learned by Alice in Stages~1 and~2, and define $p_B$ analogously for Bob. Then
\[
    p_A\oplus p_B
    =
    \bigoplus_{i=1}^{\ceil{n/2}}\psi(u_i,v_i).
\]
Alice sends
$
    (\#_x(11)+p_A)\bmod 2
$
to Bob. Bob XORs it with $(\#_y(11)+p_B)\bmod 2$, obtaining $\IP_n(x,y)$, and sends the result to Alice in the last round.

The total number of rounds in the whole protocol is at most
\[
    2 + \frac{n+1}{2} + \frac{3(n+1)}{8} + 2
    = \frac{7(n+1)}{8} + 4
    < \frac{7n}{8} + 5.
\]
Since the number of rounds is an integer, it is at most
$
\left\lceil\frac{7n}{8}\right\rceil+4.
$\qed
\end{proof}

\subsection{Disjointness}
\emph{The Disjointness function} $\DISJ_n:\zon\times\zon\to \zo$ is defined by 
\[
\DISJ_n(x,y) = 1 \iff \forall i\in\{1,\dotsc,n\}: x_i \neq 1 \lor y_i \neq 1.
\]
The deterministic classical communication complexity of Disjointness is $n+1$. We show that it can be computed more efficiently in the half-duplex model with zero.

\begin{theorem}\label{thm:ub-DISJ}
For all $n\in\Nat$, $\Co(\DISJ_n) \le 0.6615n + O(\log^2 n)$.
\end{theorem}

\begin{proof}[Sketch]
    We describe a~recursive protocol. Let $\alpha$ be a~parameter that we will define later. The players split their inputs into blocks of length~$2$ and, depending on the frequencies of the four possible blocks, follow one of two branches.

    In the first branch, after $n/2+O(\log n)$ rounds, the players either detect an intersection and output $0$, or eliminate at least $\alpha n/2$ block positions and reduce the problem to $\DISJ_{n'}$ for
    \[
        n'\le \frac{1-\alpha}{2}n.
    \]
    In the second branch, after $n/2+O(\log n)$ rounds, the players either detect an intersection and output $0$, or the remaining instance reduces to Equality on at most $\alpha n/2$ bits, which can be solved in
    \[
        \frac{\alpha}{2\log_2 3}n+O(\log n)
    \]
    rounds.
    Therefore,
    \[
        T(n)\le
        \max\set*{
            \frac n2+T\left(\frac{1-\alpha}{2}n\right),
            \left(\frac12+\frac{\alpha}{2\log_2 3}\right)n
        }
        +O(\log n).
    \]
    Analyzing this recurrence for $\alpha = 0.5118$ yields
    \[
        T(n)\le 0.6615 n+O(\log^2 n).
    \]
    The full proof is provided in Appendix~\ref{app:disj-param}.\qed
\end{proof}

\section{Complexity of Random Functions}\label{sec:oracle}

Communication with a~single-bit equality oracle ($\EQ_1$) can be viewed as a~process in which Alice and Bob interact through a~third party, Charlie. In each round, each player sends one bit to Charlie, who tells them only whether the two bits are equal. Based on this information, they update their knowledge and choose the next bits to send. This communication defines a~protocol that gradually restricts the set of possible inputs: in each round, since each player can deduce the other player's bit from their own bit and Charlie's answer, the current rectangle of inputs is partitioned into up to four subrectangles (depending on the pair of bits sent). See \cite{Babai1986,Jan1998,ChattopadhyayLV19} for background on communication complexity with oracles.

It is also easy to see that the communication complexity with a~single-bit equality oracle for a~function $f$ (denoted $\classP^{\EQ_1}(f)$) is at most the classical communication complexity $\D(f)$. Indeed, each round of a~classical protocol can be simulated by a~round in the $\EQ_1$ model: one player sends a~fixed (constant) bit to Charlie, while the other sends the bit they would have sent in the classical protocol.

We now turn to uniformly random Boolean functions $f\colon\zon\times\zon\to\zo$.

For ordinary deterministic communication protocols, the complexity of a~random function follows from a~standard counting argument.
Applying the same argument directly to half-duplex protocols is less straightforward.
A player's local state is not determined by a~single public transcript: depending on whether the player sends or receives, different actions of the other player may be indistinguishable, and a~single local history may therefore be compatible with many global executions.
A naive count of protocol trees consequently overcounts the number of relevant local strategies too severely to yield the desired bounds.

For the models with zero and with an adversary, we avoid this difficulty by comparing them with communication through a~single-bit equality oracle.
For the model with silence, we instead count only input--node pairs that are actually reachable.

\begin{theorem}\label{thm:random-eq1}
    Let $f:\{0,1\}^n\times\{0,1\}^n\to\{0,1\}$ be chosen uniformly at
    random. Then, with probability $1-o(1)$,
    \[
    n-1
    \le
    \classP^{\EQ_1}(f)
    \le
    n+1.
    \]
    In particular,
    $\classP^{\EQ_1}(f)\ge n-1$
    with probability $1-o(1)$.
\end{theorem}

\begin{proof}[Sketch]
    Let $N_d$ be the number of functions computable by protocols with the $\EQ_1$ oracle of depth at most $d$.
    The oracle-answer histories form a~binary tree with $2^d-1$ internal nodes. At every node, Alice and Bob choose Boolean functions of their respective inputs, while the output behavior is determined by at most $4^d$ full pair transcripts. Hence,
    \[
        N_d\le
        2^{2^{n+1}(2^d-1)+4^d}.
    \]
    Setting $d=n-2$, we get
    $
        \log_2 N_d\le (9/16)\cdot4^n.
    $
    Since there are $2^{4^n}$ Boolean functions, the probability that a~uniformly random function has complexity at most $n-2$ is $o(1)$. Thus,
    $
        \classP^{\EQ_1}(f)\ge n-1
    $
    with probability $1-o(1)$. The upper bound follows from
    $
        \classP^{\EQ_1}(f)\le \D(f)\le n+1.
    $
    The full proof is given in Appendix~\ref{app:random-eq1}.\qed
\end{proof}
\begin{corollary}
    For any function $f$, it holds that $\classP^{\EQ_1}(f) \le \Do(f) \le \Da(f)$.
\end{corollary}

\begin{proof}
    Given a~protocol in the half-duplex model with zero, encode both
    $\receive$ and $\send{0}$ by the bit $0$, and encode $\send{1}$ by the
    bit $1$. In every round, the players send these encoded bits to the
    $\EQ_1$ oracle.

    If a~player receives in the original protocol, the reconstructed bit
    of the other player is exactly the bit they would receive in the
    half-duplex model with zero. If a~player sends, they ignore the oracle
    answer and follow the transition corresponding to their own sent bit.
    Thus, every zero-model protocol can be simulated without increasing
    its depth, and
    \[
    \classP^{\EQ_1}(f)\le\Do(f).
    \]

    Moreover, every protocol that is correct against arbitrary values
    supplied in silent rounds is also correct when these values are fixed
    to zero. Hence,
    $
    \Do(f)\le\Da(f).
    $\qed
\end{proof}

\begin{corollary}\label{Cor:random-lb}
    Let $f:\{0,1\}^n\times\{0,1\}^n\to\{0,1\}$ be chosen uniformly at
    random. Then, with probability $1-o(1)$,
    $
    n-1
    \le
    \Do(f)
    \le
    \Da(f)
    \le
    n+1.
    $
    In particular, the half-duplex complexities with zero and with an
    adversary are both at least $n-1$ with high probability.
    \end{corollary}

    \begin{proof}
    The lower bound follows from \Cref{thm:random-eq1} and the preceding
    corollary. For the upper bound, every classical protocol is a~valid
    protocol in the model with an adversary, since it uses neither silent
    nor wasted rounds. Therefore,
    $
    \Da(f)\le\D(f)\le n+1.
    $\qed
\end{proof}

\begin{theorem}\label{thm:random-silence}
    Let $f:\{0,1\}^n\times\{0,1\}^n\to\{0,1\}$ be chosen uniformly at
    random. Then, with probability $1-o(1)$,
    $
        \left\lfloor{n}/{\log_2 3}\right\rfloor
        \le
        \Cs(f)
        \le
        \left\lceil{n}/{\log_2 3}\right\rceil+1.
    $
\end{theorem}

\begin{proof}[Sketch]
    The upper bound follows from ternary encoding.
    For the lower bound, we count protocols using only reachable input--node pairs;
    the resulting counting bound shows that protocols of depth below
    $\lfloor n/\log_2 3\rfloor$ compute only a vanishing fraction of all Boolean functions.
    The full proof is given in Appendix~\ref{app:random-silence}.\qed
\end{proof}

\section{Conclusion}

We obtained new upper bounds for Inner Product
and Disjointness and determined the typical
half-duplex communication complexity of random
Boolean functions in all three models
(see \Cref{sec:results}).

We conclude with the following open problems:
\begin{enumerate}
    \item Improve the best known bounds for $\Co(\IP_n)$. In contrast to the model with silence, the gap in the model with zero is still substantial.

    \item Close the gaps between the lower and upper bounds for $\Co(\DISJ_n)$ and $\Cs(\DISJ_n)$.

    \item For every half-duplex model, find an explicit Boolean function of maximum communication complexity.
\end{enumerate}

\begin{credits}
\subsubsection{\ackname}
Research is supported by PJSC «Gazprom Neft», 
aggr. ~\#$\Gamma\Pi$H-26/03000/ 00502/P.

\subsubsection{\discintname}
The authors have no competing interests to declare
that are relevant to the content of this article.
\end{credits}
\bibliographystyle{splncs04}
\bibliography{ref}

%%%%%%%%%%%%%%%%%%%%%%%%%%%%%%%%%%%%%%%%%%%%%%%%%%%%%%%%%%%%%

\appendix
\renewcommand{\theHsection}{\Alph{section}}
\section{Omitted Proofs}\label{app:proofs}

\subsection{Proof of \Cref{thm:ub-DISJ}}
\label{app:disj-param}

The proof is based on the following more general statement.
\begin{lemma}\label{lm:DISJ-param}
    Let \(\alpha\in[0,1]\), and define
    \[
    a(\alpha):=
    \max\set*{
        \frac{1}{1+\alpha},
        \frac{1}{2}+\frac{\alpha}{2\log_2 3}
    }.
    \]
    Then, for every \(n\in\Nat\),
    \[
    \Co(\DISJ_n)\le a(\alpha)n+O(\log^2 n).
    \]
\end{lemma}
\Cref{thm:ub-DISJ} follows from the lemma by taking $\alpha=0.5118$. 
\begin{proof}[of \Cref{thm:ub-DISJ}]
    For $\alpha=0.5118$, 
    \[ 
    a(\alpha) = \max\set*{ \frac{1}{1+\alpha}, \frac{1}{2}+\frac{\alpha}{2\log_2 3} } <0.6615. 
    \]
    The claim follows from \Cref{lm:DISJ-param}.\qed
\end{proof}

\begin{proof}[of \Cref{lm:DISJ-param}]
    We describe a~recursive protocol and analyze its worst-case number of rounds. Inputs of bounded length are handled by the trivial protocol; this affects only the constant hidden in the $O(\log^2 n)$ term.

    \paragraph*{Reduction to Even Length.}
    If $n$ is odd, the players exchange $x_n$ and $y_n$, the last bits of their inputs, using two rounds of communication. If $x_n=y_n=1$, then both players output $0$ and terminate. Otherwise, they discard the last coordinate. In the rest of the proof, we assume that $n$ is even.

    \paragraph*{Pair Counting.}
    Similarly to the previous proofs, Alice and Bob will view their inputs $x,y\in\zon$ as sequences of $n/2$ blocks of length $2$.

    First, Bob sends Alice the three numbers
    $\#_y(00)$, $\#_y(01)$, and $\#_y(10)$. Alice then computes
    \[
        \#_y(11)=n/2-\#_y(00)-\#_y(01)-\#_y(10).
    \]
    Alice sends the analogous three numbers to Bob. Since every counter is
    at most $n/2$, this stage requires $O(\log n)$ rounds.
    
    Consider the following four inequalities:
    \[
    \begin{array}{ll}
        \#_x(01)+\#_y(01)\ge \alpha n/2,&
        \#_x(00)+\#_x(11)\ge (1-\alpha)n/2, \\
        \#_x(10)+\#_y(10)\ge \alpha n/2,& 
        \#_y(00)+\#_y(11)\ge (1-\alpha)n/2.
    \end{array}
    \]
    We claim that at least one of these four inequalities holds. Indeed, if all four inequalities are false simultaneously, then 
    \begin{multline*}
        (\#_x(00)+\#_x(01)+\#_x(10)+\#_x(11))+
        (\#_y(00)+\#_y(01)+\#_y(10)+\#_y(11))\\
        < 2(\alpha n/2 + (1-\alpha)n/2) = n.
    \end{multline*}
    This contradicts the fact that there are exactly $n$ block occurrences across the two inputs, so at least one of the four inequalities is true.
    We consider these cases separately.
    Since all these counters are known to both players, they can determine which inequalities hold. If several inequalities hold, the players choose the first one in the displayed order.
    
    \paragraph*{Type 1 Branch.}
    Suppose that $\#_x(01)+\#_y(01)\ge \alpha n/2$.
    In $n/2$ rounds, the players iterate over their blocks, one block per round, and send $1$ every time the current block is $01$; on all other blocks, the players receive.
    Each player sets a~rejection flag in either of the following cases:
    \begin{enumerate}
        \item the number of received $1$'s is smaller than the number of
        $01$ blocks in the other player's input; this means that a~wasted
        round with block pair $(01,01)$ occurred;
        \item the player receives $1$ while their own block is $11$;
        this means that the block pair is $(11,01)$ or $(01,11)$.
    \end{enumerate}
    In either case, the inputs are not disjoint. The players exchange their
    rejection flags using two rounds and terminate with output $0$ if
    either flag is set.

    \paragraph*{Input Compression.}
    If neither rejection flag is set, the pair $(01,01)$ does not occur. Hence, the positions in which Alice has block $01$ and those in which Bob has block $01$ are disjoint, and their total number is
    \[
        \#_x(01)+\#_y(01)\ge \alpha n/2.
    \]
    All these positions are known to both players: a~player whose block is not $01$ receives $1$ exactly when the other player's block is $01$, while a~player with block $01$ already knows that the position must be eliminated. Thus, at most $(1-\alpha)n/2$ positions remain.

    Now the players construct new inputs $x',y'$ of length $n'\le (1-\alpha)n/2$ by replacing blocks in $x,y$ (ignoring eliminated positions) with individual bits using the following rules:
    \[
        00\mapsto 0,\quad 10\mapsto 1,\quad 11\mapsto 1.
    \]
    For every remaining position, the original blocks intersect if and only
    if both corresponding compressed bits are $1$. Therefore,
    \[
        \DISJ_n(x,y)=\DISJ_{n'}(x',y').
    \]
    The players then recursively solve the resulting instance of length $n'$.

    The case $\#_x(10)+\#_y(10)\ge \alpha n/2$ is symmetric after exchanging the first and second coordinates within each block. In this case, the compression rule is
    \[
        00\mapsto 0,\qquad 01\mapsto 1,\qquad 11\mapsto 1.
    \]

    \paragraph*{Type 2 Branch.}
    Without loss of generality, assume that $\#_x(00)+\#_x(11)\ge (1-\alpha)n/2$. The case $\#_y(00)+\#_y(11)\ge (1-\alpha)n/2$ is symmetric.

    In $n/2$ rounds, the players iterate over their blocks, one block per round, and send $1$ every time the current block is $00$; on all other blocks, the players receive. During these rounds, a~player sets a~rejection flag if their own block is $11$ and they receive $0$. Since the only transmitted bit is $1$, receiving $0$ means that the other player also receives and therefore has a~block different from $00$. Hence, the two blocks intersect. The players exchange their rejection flags using two rounds and terminate with output $0$ if either flag is set.
    
    If neither rejection flag is set, every block $11$ is paired with a~block $00$ on the other side. Moreover, both players know all positions in which at least one block is $00$: a~player whose block is different from $00$ receives $1$ exactly when the other player's block is $00$, while a~player with block $00$ already knows that the position must be eliminated.

    Eliminating these positions also eliminates every position containing a~block $11$. In particular, all positions in which Alice has block $00$ or $11$ are eliminated. By the assumed inequality, their number is at least
    \[
        \#_x(00)+\#_x(11)\ge(1-\alpha)n/2.
    \]
    Therefore, at most $\alpha n/2$ positions remain, and every remaining block is either $01$ or $10$.

    Now the players construct new inputs $x',y'$ of length $n'\le \alpha n/2$ by replacing blocks in $x,y$ (ignoring eliminated positions) with individual bits using the following rules:
    \[
        \text{Alice:}\quad 01\mapsto 0,\quad 10\mapsto 1,\qquad 
        \text{Bob:}\quad 01\mapsto 1,\quad 10\mapsto 0.
    \]
    The remaining instance of Disjointness reduces to Equality:
    \[
        \DISJ_n(x,y)=\EQ_{n'}(x',y').
    \]
    Equality in the half-duplex model with zero can be solved in
    \[
        \frac{n'}{\log_2 3}+O(\log n')
        \le
        \frac{\alpha}{2\log_2 3}n+O(\log n)
    \]
    rounds~\cite{HIMS18full}.

    \paragraph*{Recurrence Analysis.}
    Let $T(n)$ be the upper bound on the number of rounds.
    Then
    \[
    \begin{aligned}
    \text{Type 1:}\qquad
    &T(n)\le \frac{n}{2}+T(n')+O(\log n),
    && n'\le \frac{1-\alpha}{2}n,\\
    \text{Type 2:}\qquad
    &T(n)\le
    \left(\frac{1}{2}+\frac{\alpha}{2\log_2 3}\right)n+O(\log n).
    \end{aligned}
    \]
    
    \textbf{Linear Coefficient.}
    For the Type~1 branch, by the definition of $a(\alpha)$,
    \[
        a(\alpha)\ge \frac{1}{1+\alpha}
        \Longleftrightarrow
        \frac{1}{2}
        +a(\alpha)\frac{1-\alpha}{2}
        \le a(\alpha).
    \]
    Hence, if the recursive call has size
    $n'\le (1-\alpha)n/2$, then
    \[
        \frac{n}{2}+a(\alpha)n'\le a(\alpha)n.
    \]
    For the Type~2 branch,
    \[
        \frac{1}{2}+\frac{\alpha}{2\log_2 3}
        \le a(\alpha).
    \]
    Thus, the total linear contribution is at most $a(\alpha)n$.

    \textbf{Lower-Order Terms.}
    Only the Type~1 branch is recursive, and every recursive call shrinks
    the input length to at most $((1-\alpha)/2)n\le n/2$.
    Therefore, the recursion depth is $O(\log n)$. Since each level adds
    $O(\log n)$ rounds, the total lower-order contribution is
    $O(\log^2 n)$. Hence,
    $
        T(n)\le a(\alpha)n+O(\log^2 n).
    $\qed
\end{proof}

\subsection{Proof of \Cref{thm:random-eq1}}
\label{app:random-eq1}

\begin{proof}
    Let $N_d$ be the number of functions computable by protocols with the
    $\EQ_1$ oracle of depth at most $d$. After adding dummy rounds, we may
    assume that every protocol has depth exactly $d$.
    
    The oracle returns one bit, so its answer histories form the full binary
    tree of depth $d$. For every history $h\in\{0,1\}^{<d}$, since each player's input together with $h$ determines all bits sent in earlier rounds, the next bits
    sent by Alice and Bob are Boolean functions of their respective inputs.
    Since there are $2^d-1$ such histories, these functions can be chosen in
    at most
    \[
        \left(2^{2^n}\right)^{2(2^d-1)}
    \]
    ways.
    
    In each round, the ordered pair of sent bits has four possible values.
    Moreover, each player can reconstruct this pair from their own bit and
    the oracle's answer. Hence, the output can be specified as a~function of
    the full pair transcript $\tau\in(\{0,1\}^2)^d$. There are at most $4^d$
    such transcripts and therefore at most $2^{4^d}$ choices of outputs.

    For a~fixed full pair transcript $\tau$, the set of input pairs producing $\tau$ is a~rectangle $A_\tau\times B_\tau$.
    Since both players must output the correct value after this transcript, the computed function must be constant on this rectangle.
    Thus, one output bit per full pair transcript is sufficient to specify the output behavior of the protocol.
    Consequently,
    \[
        N_d
        \le
        2^{2^{n+1}(2^d-1)+4^d}.
    \]
    
    Set $d=n-2$. Then
    \[
        \log_2 N_d
        \le 2^{n+1}(2^{n-2}-1)+4^{n-2}
        \le \frac{9}{16}4^n.
    \]
    Since there are $2^{4^n}$ Boolean functions on
    $\{0,1\}^n\times\{0,1\}^n$,
    \[
        \Pr\left[\classP^{\EQ_1}(f)\le n-2\right]
        \le 2^{-\frac{7}{16}4^n}
        =o(1).
    \]
    Thus, $\classP^{\EQ_1}(f)\ge n-1$ with probability $1-o(1)$.
    Finally,
    \[
        \classP^{\EQ_1}(f)\le\D(f)\le n+1
    \]
    for every $f$.\qed
\end{proof}

\subsection{Proof of \Cref{thm:random-silence}}
\label{app:random-silence}

\begin{proof}
    Let $N_d$ be the number of functions computable by protocols of depth
    at most $d$. Extend every protocol to depth exactly $d$ and embed each
    of its two protocol trees into the full $5$-ary tree of depth $d$, ordering the outgoing edges of every internal node according to the five events in $\Evs$.
    
    For each fixed input of a~player, at most $3^t$ nodes at level $t$
    are reachable: sending leads to one child, while listening leads to
    at most three children, corresponding to $\received{0}$, $\received{1}$, or $\silence$.
    Hence, over all internal levels, the number of reachable input--node pairs for each player is at most
    \[
        2^{n-1}(3^d-1).
    \]
    Since the set of reachable pairs at level $t$ is determined by the actions chosen at earlier levels and every such pair is assigned one of three actions, the local strategies of both players can be chosen in at most
    \[
        3^{2^n(3^d-1)}
    \]
    ways. Choosing the output labels of the leaves of the two full $5$-ary trees additionally gives
    \[
        N_d
        \le
        3^{2^n(3^d-1)}2^{2\cdot 5^d}
        =
        2^{(\log_2 3)2^n(3^d-1)+2\cdot 5^d}.
    \]

    Set $d=\lfloor n/\log_2 3\rfloor-1$. Then
    $3^d\le 2^n/3$, and since $\log_3 5<2$, we also have $5^d=o(4^n)$.
    Therefore,
    \[
        \log_2 N_d
        \le
        \left(({\log_2 3})/{3}+o(1)\right)4^n.
    \]
    Since there are $2^{4^n}$ Boolean functions on
    $\{0,1\}^n\times\{0,1\}^n$, we have
    \[
        \Pr\bigl[\Cs(f)\le d\bigr]
        \le
        2^{-\left(1-({\log_2 3})/{3}-o(1)\right)4^n}
        =
        o(1).
    \]
    Thus, $\Cs(f)\ge\lfloor n/\log_2 3\rfloor$ with probability
    $1-o(1)$.

    Note that in the half-duplex communication model with silence, we have
    \[
        \Cs(f)\le\lceil n/\log_2 3\rceil+1
    \]
    for every Boolean $f$ via ternary encoding.\qed
\end{proof}

\end{document}